\documentclass[aps,prx,superscriptaddress,twocolumn,nofootinbib,floatfix]{revtex4-2}

\usepackage{amssymb}
\usepackage{amsmath}
\usepackage{appendix}
\usepackage{times}
\usepackage{graphicx}
\usepackage{subeqnarray}
\usepackage{bbold}
\usepackage{enumerate}
\usepackage{color}
\usepackage{bm}
\usepackage[colorlinks=true, letterpaper=true, pdfstartview=FitV,
linkcolor=blue, citecolor=blue, urlcolor=blue]{hyperref}

\usepackage[normalem]{ulem}

\setcitestyle{super,open={},close={}}
\renewcommand{\onlinecite}[1]{\nocite{#1}\citenum{#1}}
\makeatletter
\renewcommand\@biblabel[1]{#1.}
\makeatother

\begin{document}

\title{Orbital-Altermagnetic Sliding Multiferroics for Nonvolatile Orbitronics}

\author{Jianhua Wang}
\affiliation{School of Materials Science and Engineering, Tiangong University, Tianjin 300387, China}
\affiliation{Science, Mathematics and Technology (SMT) Cluster, Singapore University of Technology and Design, Singapore 487372, Singapore}

\author{Shibo Fang}
\email{shibo\_fang@sutd.edu.sg}
\affiliation{Science, Mathematics and Technology (SMT) Cluster, Singapore University of Technology and Design, Singapore 487372, Singapore}

\author{Qiang Li}
\affiliation{Department of Physics, Hubei Minzu University, Enshi 445000, China}
\affiliation{Science, Mathematics and Technology (SMT) Cluster, Singapore University of Technology and Design, Singapore 487372, Singapore}

\author{Yuliang Liu}
\affiliation{School of Physics and Optoelectronic Engineering, Ludong University, Yantai 264025, China}
\affiliation{Science, Mathematics and Technology (SMT) Cluster, Singapore University of Technology and Design, Singapore 487372, Singapore}

\author{Yue Li}
\affiliation{School of Physics, Beihang University, Beijing 100191, China}
\affiliation{Science, Mathematics and Technology (SMT) Cluster, Singapore University of Technology and Design, Singapore 487372, Singapore}

\author{Xiaodong Zhou}
\affiliation{School of Physical Science and Technology, Tiangong University, Tianjin 300387, China}

\author{Wenhong Wang}
\email{wenhongwang@tiangong.edu.cn}
\affiliation{School of Materials Science and Engineering, Tiangong University, Tianjin 300387, China}

\author{Yee Sin Ang}
\email{yeesin\_ang@sutd.edu.sg}
\affiliation{Science, Mathematics and Technology (SMT) Cluster, Singapore University of Technology and Design, Singapore 487372, Singapore}

\begin{abstract}
Sliding multiferroics offer a promising platform for
fast, energy-efficient, and nonvolatile electrical
control of magnetism through electric-polarization switching
driven by low-barrier interlayer sliding.
Extending this concept to orbital altermagnetism would bring the same
advantages to orbitronics.
Here, we propose the concept of orbital-altermagnetic sliding multiferroicity,
in which sliding ferroelectricity controls momentum-dependent orbital
polarization.
First-principles calculations demonstrate this concept in bilayer CuCl$_2$,
where ferroelectric switching reverses the in-plane orbital altermagnetism
while preserving the out-of-plane one.
The orbital Hall conductivity follows the same rule: its component with
in-plane orbital polarization changes sign upon switching, whereas its
component with out-of-plane orbital polarization is unchanged.
These results point to nonvolatile orbitronic memories based on sliding
ferroelectrics.

\end{abstract}

\maketitle
\section{Introduction}
Multiferroicity, characterized by the coexistence of two or more ferroic orders in a single phase, provides a route to cross-control between distinct order parameters~\cite{Spaldin2005Renaissance,Eerenstein2006Multiferroic,Ramesh2007Multiferroics}.
Among emerging multiferroic systems, sliding multiferroics are particularly attractive because they exploit sliding ferroelectricity, where the electric polarization $\bm{P}$ is switched by changing the relative stacking configuration of van der Waals layers through interlayer sliding~\cite{Bennett2024Stacking,Pakdel2024Stacking,Stern2025Polytypes,Yu2026Recent}.
Microscopically, the weak coupling between layers enables polarization switching through low-energy-barrier sliding while largely preserving the intralayer structures~\cite{Yasuda2021Stacking,ViznerStern2021Interfacial,Yue2024Atomic}.
Macroscopically, ferroelectric switching can be achieved through collective domain-wall motion without the need for domain nucleation, while the limited mobility of charged defects further contributes to enhanced fatigue resistance~\cite{Bian2024Developing,Ke2025Superlubric,Chen2026Deterministic}.
These features make sliding multiferroics suitable for fast, low-power, and durable nonvolatile control of material properties~\cite{Bai2025Subnanosecond,Wang2026Giant}.

Recent advances in sliding multiferroicity have demonstrated
the possibility of electrically controlling unconventional
magnetic states, as exemplified by sliding-ferroelectric
altermagnets and hybrid-parity sliding
multiferroics~\cite{Zhu2025Sliding,Sun2026SixState,
Guo2026HybridParity,Lu2026Sliding,Guo2026SlidingMetal}.
The coupling between sliding ferroelectricity and unconventional
magnetism enables nonvolatile electrical control of
the momentum-dependent spin polarization $\bm{S}(\bm{k})$ and its associated transport
responses~\cite{Gu2025Ferroelectric,Song2025Electrical,
Guo2026SlidingMetal}.
Beyond spin, orbital multiferroicity and orbital magnetoelectric
effects have made the orbital polarization $\bm{L}$, that is, the
orbital angular momentum carried by electronic states, a target for
electrical control~\cite{xfjn-ddxb,Hu2026InPlane}.
In this context, orbital altermagnetism has emerged as a new
form of unconventional magnetism, characterized by compensated
orbital magnetic moments in real space and an alternating
momentum-dependent orbital polarization $\bm{L}(\bm{k})$, with components $L_x(\bm{k})$, $L_y(\bm{k})$, and $L_z(\bm{k})$~\cite{Pan2026OrbitalAltermagnetism}.
Orbital altermagnetism could play for orbitronics the role
that spin altermagnetism plays for spintronics, especially now
that orbital currents and orbital torques are measured
experimentally~\cite{Choi2023OrbitalHall,
Ding2020Harnessing,Ding2024Orbital}.
However, whether sliding ferroelectricity can coexist with
orbital altermagnetism and how their coupling can enable
electrical switching of $\bm{L}(\bm{k})$ remain open
questions.

To this end, we introduce the concept of orbital-altermagnetic sliding multiferroicity, in which interlayer sliding enables ferroelectric control of $\bm{L}(\bm{k})$. Symmetry analysis and first-principles calculations reveal coexisting in-plane and out-of-plane orbital altermagnetism in bilayer CuCl$_2$, where ferroelectric switching reverses $L_x(\bm{k})$ while preserving $L_z(\bm{k})$. This component-selective switching is directly reflected in the intrinsic orbital Hall conductivity: the $L_x$-polarized orbital Hall conductivity $\sigma_{xy}^{L_x}$ reverses sign, whereas its $L_z$-polarized counterpart $\sigma_{xy}^{L_z}$ is preserved. Sliding ferroelectricity therefore provides nonvolatile control of individual orbital-polarization components.

\begin{figure*}[t]
\centering
\includegraphics[width=0.96\textwidth]{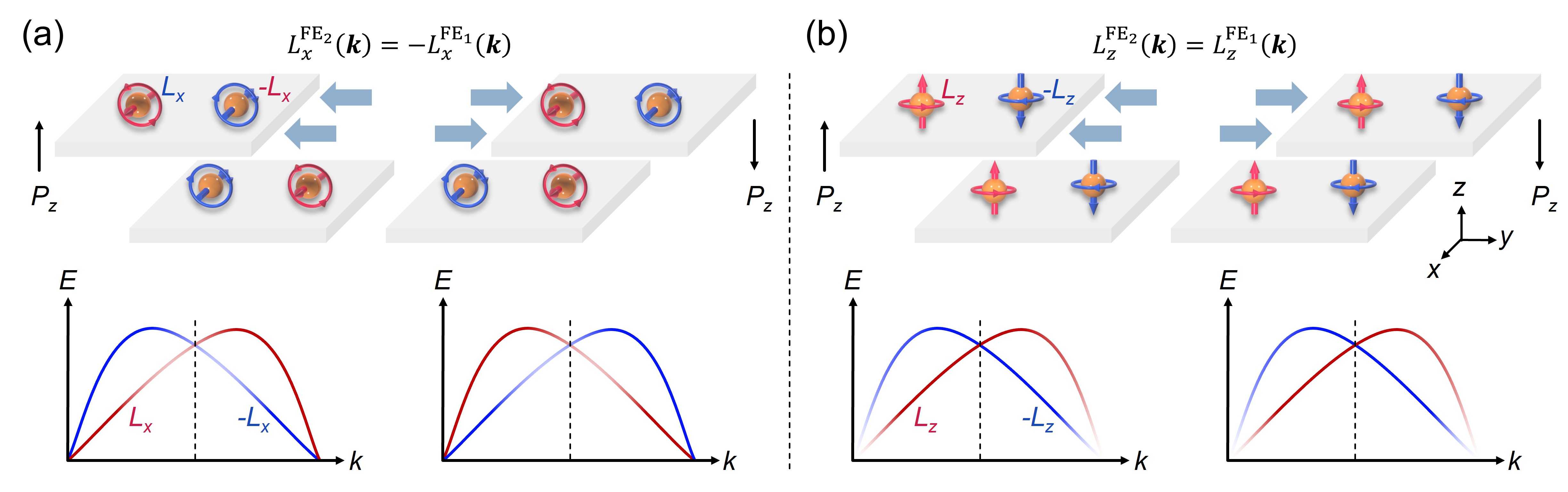}
\caption{\textbf{Sliding-ferroelectric control of orbital altermagnetism.}
(a) The orbital polarization $L_x(\bm{k})$ of the corresponding bands reverses upon ferroelectric switching.
(b) The orbital polarization $L_z(\bm{k})$ of the corresponding bands is preserved.}
\label{fig1}
\end{figure*}

\section{Results}
\subsection{Concept of orbital-altermagnetic sliding multiferroicity}

Orbital magnetization can be understood from two distinct perspectives: the modern Berry-phase theory and the atom-centered approximation (ACA)~\cite{Bruno1989TightBinding,Xiao2010Berry}. The modern theory gives a quantum-geometric description of periodic crystals that includes both local and itinerant contributions, but only its out-of-plane component is rigorously defined in two-dimensional (2D) systems~\cite{Xiao2010Berry,Pan2026OrbitalAltermagnetism}. By contrast, the ACA neglects itinerant intercell contributions but enables all three Cartesian components to be defined even in 2D systems~\cite{PhysRevLett.126.056601,PhysRevB.105.195421,nqkg-2sj7,Wang2026SpinOrbitalHall,10.1021/acs.nanolett.6c04069}.
To investigate the switching of all three components of $\bm{L}(\bm{k})$ in 2D sliding ferroelectrics, we adopt the ACA in this work, in which $\bm{L}(\bm{k})$ is evaluated as the band-resolved expectation value of the on-site orbital-angular-momentum operator $\hat{\bm{L}}$ (Supplementary Section~I).

Orbital magnetic moments originate from the spatial motion of electrons in the crystal lattice and are therefore intrinsically coupled to its spatial degrees of freedom. As time-reversal-odd axial vectors, they render orbital altermagnetism naturally describable by magnetic point-group symmetry~\cite{Pan2026OrbitalAltermagnetism}. This contrasts with the extensively studied spin altermagnetism and odd-parity magnetism, which are described by spin-space-group symmetry because spin rotations are decoupled from spatial rotations in the absence of spin-orbit coupling (SOC)~\cite{Smejkal2022Beyond,Sun2026SixState,Guo2026HybridParity}.

Building on the material criteria for orbital altermagnetism in
Ref.~\onlinecite{Pan2026OrbitalAltermagnetism}, we formulate three symmetry
requirements for switching orbital altermagnetism through sliding
ferroelectricity: (i) The magnetic point group allows orbital altermagnetism. (ii) The layer group is compatible with ferroelectricity. (iii) The symmetry operation connecting the two ferroelectric states simultaneously reverses the out-of-plane component of $\bm{P}$ and certain components of $\bm{L}(\bm{k})$, establishing a coupling between ferroelectricity and orbital altermagnetism.

To fulfill requirements (i) and (ii), we consider a bilayer magnet
with the magnetic point group $m$, which consists of the identity and
the mirror $M_y$ perpendicular to the $y$ axis. Since $\bm{L}$
transforms as an axial vector, $M_y$
imposes $L_{x,z}(k_x,k_y)=-L_{x,z}(k_x,-k_y)$ and
$L_y(k_x,k_y)=L_y(k_x,-k_y)$. As shown in Fig.~\ref{fig1}, both
$L_x(\bm{k})$ and $L_z(\bm{k})$ can therefore be orbital-altermagnetic, allowing
the coexistence of in-plane and out-of-plane orbital altermagnetism,
whereas orbital altermagnetism in $L_y(\bm{k})$ is not symmetry-protected.
In addition, the polar group $m$ permits
a spontaneous $\bm{P}$ within the $xz$ plane, including
the out-of-plane component $P_z$ commonly observed in experimental
sliding ferroelectrics.

\begin{figure*}[t]
\centering
\includegraphics[width=0.8\textwidth]{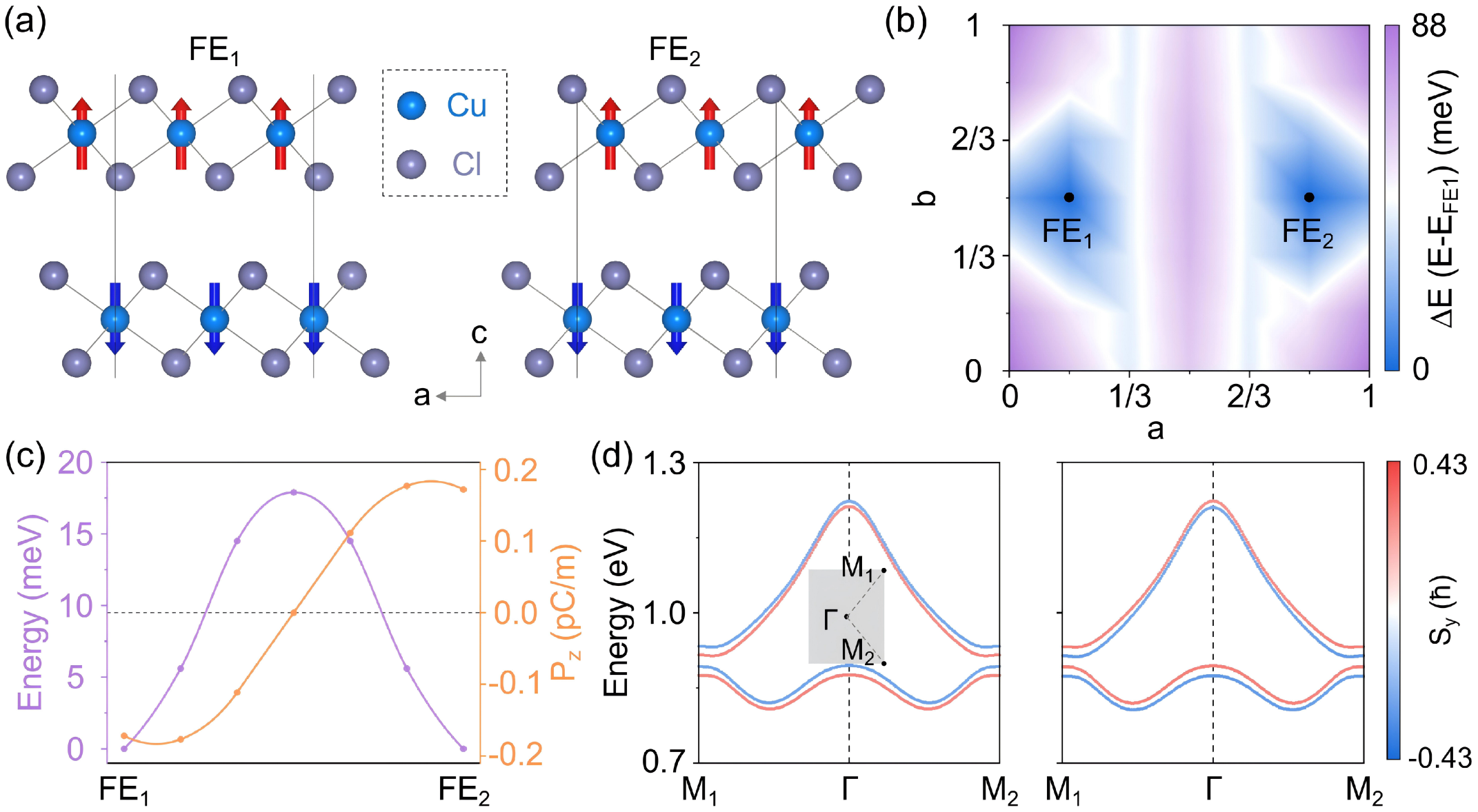}
\caption{\textbf{Structural and electronic properties of sliding-ferroelectric bilayer CuCl$_2$.} (a) Crystal structures of FE$_1$ and FE$_2$. Red and blue arrows mark antiparallel Cu magnetic moments along $\pm y$; the drawn arrow direction is schematic. (b) Relative energies of different translational stackings in bilayer CuCl$_2$. (c) Energy barrier along the minimum-energy path between FE$_1$ and FE$_2$ and the corresponding evolution of $P_z$. (d) Band structures of FE$_1$ and FE$_2$ with spin-orbit coupling, with the color denoting the Cu-projected $S_y$ in units of $\hbar$. The left inset shows the Brillouin zone with the high-symmetry points $M_1$ (0.5, 0.5, 0) and $M_2$ (0.5, $-$0.5, 0).}
\label{fig2}
\end{figure*}

To fulfill requirement (iii), we further consider the symmetry
relation between the two ferroelectric states, denoted FE$_1$ and FE$_2$. Here,
we focus on a special case in which ferroelectric switching
reverses a component of $\bm{L}(\bm{k})$ without changing
$\bm{k}$. Neglecting translational
components, the only nontrivial operations that preserve all
in-plane momenta are $M_z$, $C_{2z}'$, and $\mathcal{I}'$,
where $M_z$ is the mirror perpendicular to the $z$ axis,
$C_{2z}$ is the twofold rotation about the $z$ axis, $\mathcal{I}$
is spatial inversion, and the prime denotes combination with
time reversal $\mathcal{T}$.
By excluding $\mathcal{T}$ during ferroelectric switching,
we retain only $M_z$ as the symmetry operation connecting FE$_1$
and FE$_2$.
As illustrated in Fig.~\ref{fig1}, FE$_1$ and FE$_2$
related by $M_z$ exhibit opposite $P_z$.
Because $\bm{L}$ is an axial vector, $M_z$ then yields
the switching relations
\begin{equation}
\begin{aligned}
L_x^{\mathrm{FE}_2}(\bm{k})
&=-L_x^{\mathrm{FE}_1}(\bm{k}),\\
L_z^{\mathrm{FE}_2}(\bm{k})
&=L_z^{\mathrm{FE}_1}(\bm{k}).
\end{aligned}
\label{eq:switch}
\end{equation}
Thus, ferroelectric switching reverses the in-plane orbital
altermagnetism while preserving the out-of-plane orbital
altermagnetism.

\subsection{Bilayer CuCl$_2$ as an example}

We now show that bilayer CuCl$_2$ realizes orbital-altermagnetic sliding multiferroicity. Monolayer CuCl$_2$ belongs to the CuX$_2$ family~\cite{Zhao2012CuBr2,10.1021/acsnano.4c04397}, and our calculations give it a ferromagnetic ground state (Supplementary Fig.~S1). The bilayer is constructed through the stacking operation $\{M_z|\bm{t}_0\}$, where $\bm{t}_0$ is the in-plane interlayer translation, and the corresponding crystal structure is shown in Fig.~\ref{fig2}a. The optimized bilayer has a rectangular in-plane lattice with $a=6.04$~\AA~and $b=3.72$~\AA, and an interlayer separation of approximately 3~\AA. The $x$, $y$, and $z$ axes are taken along the lattice vectors $\bm{a}$, $\bm{b}$, and $\bm{c}$, respectively. Upon bilayer formation, the layer group changes from $p2_1/b11$ in the monolayer to $pb11$ in the bilayer. Both layer-group symbols are referenced to the conventional setting, with the in-plane $x$ and $y$ axes interchanged in the coordinate system used throughout this work.

The interlayer antiferromagnetic configuration has the lowest energy among the magnetic configurations considered (Supplementary Fig.~S2), with Cu-localized magnetic moments aligned along the in-plane $y$ direction; this easy axis is robust against the $k$-point sampling and the Hubbard parameter (Supplementary Table~S1). The resulting magnetic space group is $Pc$ (No.~7.24), whose magnetic point group is $m$, with $M_y$ as the point part of the glide reflection; $m$ is among the polar magnetic point groups compatible with orbital altermagnetism. By systematically translating one layer relative to the other, we obtain the stacking-energy landscape shown in Fig.~\ref{fig2}b and identify two energetically equivalent minima at $\bm{t}_0=(\pm1/6,1/2,0)$, which correspond to FE$_1$ and FE$_2$. FE$_1$ and FE$_2$ are related by $M_z$ while preserving the same magnetic configuration, providing the structural basis for the switching of $\bm{L}(\bm{k})$ discussed below.

\begin{figure*}[t]
\centering
\includegraphics[width=0.9\textwidth]{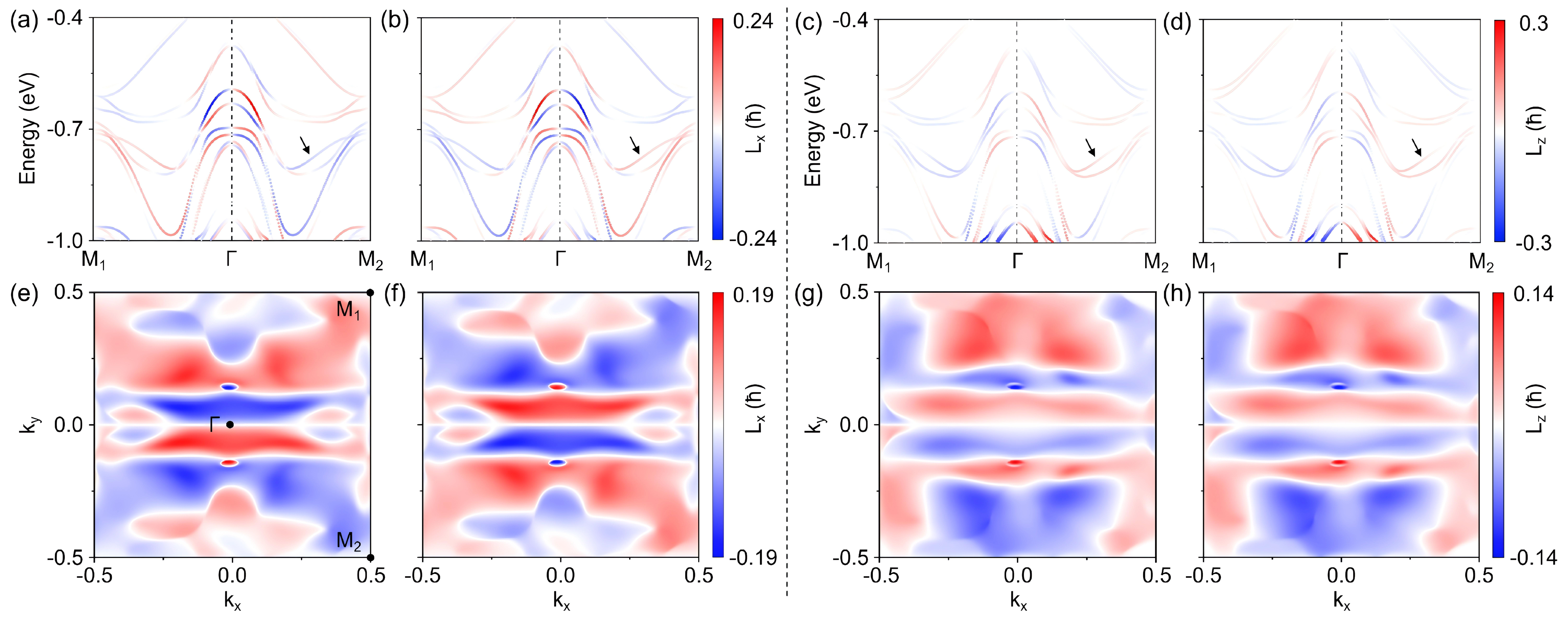}
\caption{\textbf{Component-selective switching of orbital polarization in bilayer CuCl$_2$.}
(a, b) Band structures of FE$_1$ and FE$_2$ along the $M_1$--$\Gamma$--$M_2$ path, colored by $L_x(\bm{k})$.
(c, d) Corresponding band structures colored by $L_z(\bm{k})$.
(e, f) Distributions of $L_x(\bm{k})$ in the Brillouin zone for the bands marked by black arrows in (a, b) for FE$_1$ and FE$_2$, respectively.
(g, h) Corresponding distributions of $L_z(\bm{k})$ for the bands marked by black arrows in (c, d).}
\label{fig3}
\end{figure*}

The switching path between FE$_1$ and FE$_2$ is further examined using the climbing-image nudged elastic band method. As shown in Fig.~\ref{fig2}c, the minimum-energy path passes through an intermediate nonpolar stacking and exhibits a moderate energy barrier of approximately $18$~meV per unit cell. Along this path, $P_z$ evolves continuously from about $-0.18$ to $+0.18$~pC/m and vanishes near the intermediate stacking, confirming reversible ferroelectric switching. The calculated barrier is comparable to those reported for representative
2D sliding ferroelectrics, which typically lie in the range of
several to several tens of meV per unit cell, while $P_z$ is of
the same order as that of weakly polar sliding ferroelectrics such as
bilayer WTe$_2$ and InSe~\cite{Li2017Binary,Yang2018WTe2,Yue2024Atomic}.

The band structures of FE$_1$ and FE$_2$ with SOC are shown in Fig.~\ref{fig2}d. Bilayer CuCl$_2$ consists of ferromagnetically ordered individual layers coupled antiferromagnetically across the interface, resulting in a compensated magnetic configuration with opposite layer magnetizations. Despite the compensated layer magnetizations, the band structures exhibit momentum-dependent spin splitting, as revealed by the Cu-projected $S_y$. This spin splitting primarily originates from the exchange interaction rather than SOC, as it is already present in the band structures without SOC (Supplementary Fig.~S3). FE$_1$ and FE$_2$ retain the same layer-resolved Cu magnetic moments in both magnitude and orientation, while their electronic structures are related by $M_z$. Since $S_y$ is an in-plane axial-vector component and changes sign under $M_z$, ferroelectric switching reverses $S_y$ of the corresponding bands.

\subsection{Sliding-ferroelectric control of orbital altermagnetism}

We first examine the symmetry constraints on $\bm{L}(\bm{k})$ within each ferroelectric state. In the magnetic point group $m$ with SOC, $M_y$ transforms $(L_x,L_y,L_z)$ into $(-L_x,L_y,-L_z)$ while mapping $(k_x,k_y)$ onto $(k_x,-k_y)$. Figures~\ref{fig3}a and c show the band structures of FE$_1$ colored by $L_x(\bm{k})$ and $L_z(\bm{k})$, respectively, revealing a pronounced momentum dependence of both components. The corresponding Brillouin-zone distributions in Figs.~\ref{fig3}e and g exhibit sign reversals between $M_y$-related momenta, consistent with $L_{x,z}(k_x,k_y)=-L_{x,z}(k_x,-k_y)$. These distributions, odd under $M_y$, characterize the orbital altermagnetism in bilayer CuCl$_2$~\cite{Pan2026OrbitalAltermagnetism}. In contrast, $L_y(\bm{k})$ is even under $M_y$ (Supplementary Fig.~S4) and exhibits a distinct, compensated-ferrimagnetic-like distribution associated with the oppositely magnetized layers~\cite{Liu2025Compensated}. Integration over the occupied states shows that the two Cu layers contribute opposite $L_y$ of equal magnitude, so that $L_y$ is nearly compensated (Supplementary Table~S2).

We further investigate the evolution of $\bm{L}(\bm{k})$ upon ferroelectric switching. Under $M_z$, which relates FE$_1$ and FE$_2$, $(L_x,L_y,L_z)$ transforms into $(-L_x,-L_y,L_z)$, while the in-plane momentum $\bm{k}$ is preserved. As shown in Figs.~\ref{fig3}a--d, $L_x(\bm{k})$ reverses between FE$_1$ and FE$_2$, as evidenced by the interchange of red and blue band colors, whereas $L_z(\bm{k})$ remains nearly unchanged. The underlying band dispersions are essentially preserved during switching. This behavior is further confirmed by the Brillouin-zone distributions in Figs.~\ref{fig3}e--h, where $L_x(\bm{k})$ reverses sign at the same momenta, while $L_z(\bm{k})$ retains its original distribution and magnitude. The calculations therefore confirm the switching relations in Eq.~(\ref{eq:switch}).

The momentum dependence of this switching can be further understood from the little-group symmetries at individual momenta. For instance, along the $k_y=0$ line, $M_y$ leaves each momentum invariant. Since $L_x$ and $L_z$ change sign under $M_y$, both components are symmetry-forbidden along this line. Consequently, no reversal of $L_x$ occurs at these momenta, consistent with Figs.~\ref{fig3}e and f. Away from this line, $L_x(\bm{k})$ becomes symmetry-allowed and reverses between FE$_1$ and FE$_2$ under $M_z$, whereas $L_z(\bm{k})$ remains unchanged.

\subsection{Orbital Hall signatures of ferroelectric switching}

Orbital altermagnetism is expected to produce characteristic transport responses~\cite{Pan2026OrbitalAltermagnetism}; here we focus on the orbital Hall effect, in which a transverse orbital current is generated by an applied electric field~\cite{Tanaka2008OHE,Kontani2009OHE,Choi2023OrbitalHall,Wang2026SpinOrbitalHall}. The intrinsic orbital Hall conductivity originates from the orbital Berry curvature of the electronic bands~\cite{Tanaka2008OHE,Kontani2009OHE}. Because $M_z$ relates FE$_1$ and FE$_2$, it imposes different switching relations on orbital Hall conductivities with different orbital-polarization components, giving a transport signature of the switching discussed above.

We calculate the intrinsic
orbital Hall conductivity using the Kubo formalism
~\cite{Tanaka2008OHE,Kontani2009OHE}.
The orbital-current operator for flow along direction $\alpha$
with orbital polarization $L_p$ ($p=x,y,z$) is defined as
$\hat J_\alpha^{L_p}=\{\hat v_\alpha,\hat L_p\}/2$,
where $\hat v_\alpha$ is the velocity operator and $\hat L_p$ is the $p$ component of $\hat{\bm{L}}$.
For the 2D sheet response, the interband Kubo
expression reads
\begin{equation}
\begin{aligned}
\sigma_{\alpha\beta}^{L_p}(\mu)
={}&\frac{e\hbar}{A N_{\bm{k}}}
\sum_{\bm{k}}\sum_{n\ne n'}
\bigl[f_{n\bm{k}}(\mu)-f_{n'\bm{k}}(\mu)\bigr]
\\[-2pt]
&\times\operatorname{Re}\!\left[
\frac{\mathrm{i}\,(J_\alpha^{L_p})_{nn'}\,(v_\beta)_{n'n}}
{\bigl(E_{n\bm{k}}-E_{n'\bm{k}}+\mathrm{i}\eta\bigr)^2}
\right],
\end{aligned}
\label{eq:orbital_hall}
\end{equation}
where $\beta$ is the electric-field direction, $e>0$ is the
elementary charge, $A$ is the in-plane unit-cell area, $N_{\bm{k}}$
is the number of Brillouin-zone sampling points,
$f_{n\bm{k}}(\mu)$ is the Fermi occupation of band $n$
at chemical potential $\mu$, and $E_{n\bm{k}}$ is the
corresponding band energy. The matrix elements
$(J_\alpha^{L_p})_{nn'}$ and $(v_\beta)_{n'n}$ of
$\hat J_\alpha^{L_p}$ and $\hat v_\beta$ are evaluated between
Bloch states $n$ and $n'$. The positive parameter $\eta$ accounts
for interband broadening.

\begin{figure}[t]
\centering
\includegraphics[width=0.5\textwidth]{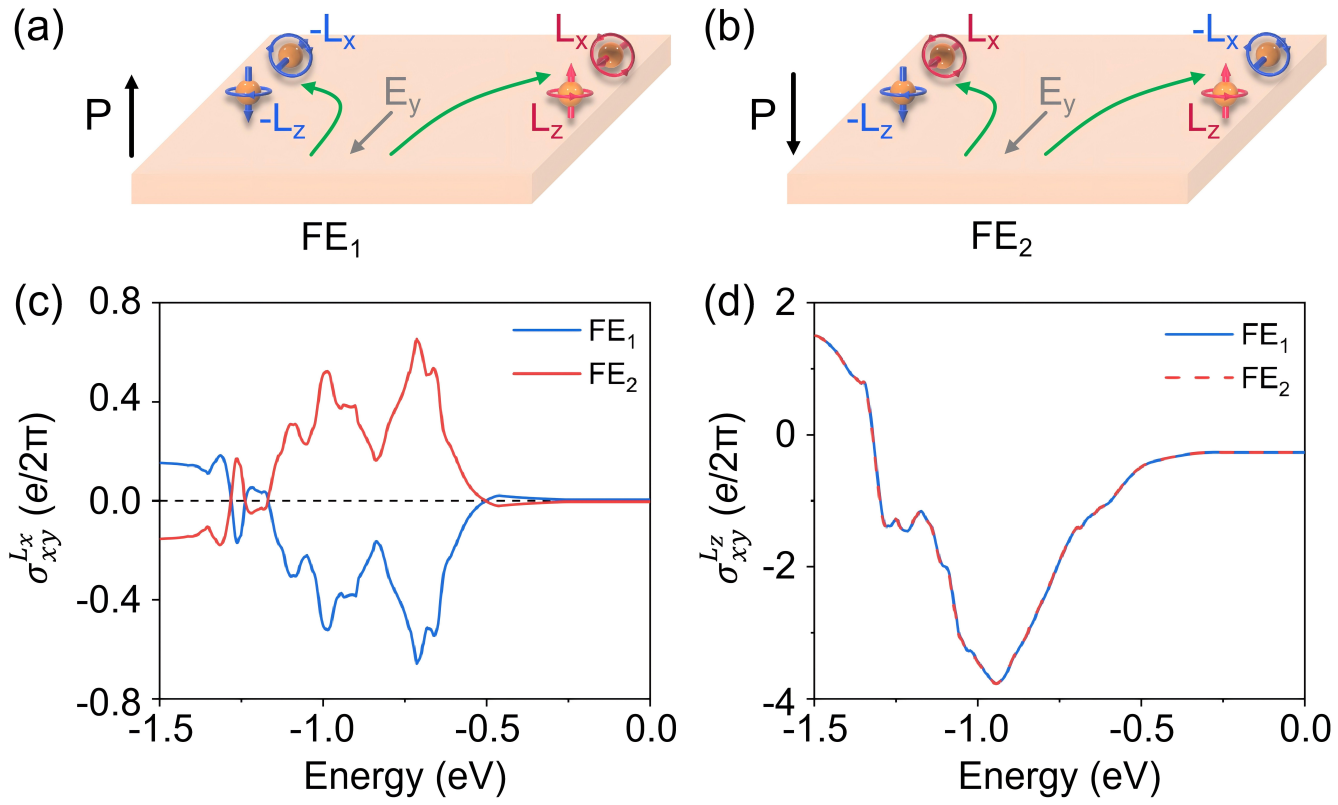}
\caption{\textbf{Orbital Hall signatures of ferroelectric switching in bilayer CuCl$_2$.}
(a, b) Schematic illustrations of the $L_x$- and $L_z$-polarized orbital Hall effects in FE$_1$ and FE$_2$.
(c, d) Calculated intrinsic orbital Hall conductivities $\sigma_{xy}^{L_x}$ and $\sigma_{xy}^{L_z}$, respectively, as functions of $\mu$ for FE$_1$ and FE$_2$.}
\label{fig4}
\end{figure}

For each ferroelectric state, the allowed orbital Hall conductivities are determined by the magnetic point group $m$. Under $M_y$, $\hat v_x$ remains unchanged, whereas $\hat v_y$ reverses sign. As discussed above, $L_x$ and $L_z$ reverse sign under $M_y$, while $L_y$ remains unchanged. For the transverse conductivity $\sigma_{xy}^{L_p}$, both orbital-current operators $\hat J_x^{L_x}$ and $\hat J_x^{L_z}$ change sign under $M_y$, as does $\hat v_y$. Consequently, the corresponding Kubo integrands are even with respect to $k_y$, allowing contributions from $M_y$-related momenta to add rather than cancel. Thus, both $\sigma_{xy}^{L_x}$ and $\sigma_{xy}^{L_z}$ are symmetry-allowed. In contrast, $\hat J_x^{L_y}$ remains invariant under $M_y$, making the corresponding integrand odd with respect to $k_y$ and enforcing $\sigma_{xy}^{L_y}=0$.

As illustrated in Figs.~\ref{fig4}a and b, the orbital Hall effect exhibits distinct switching behaviors for different orbital-polarization components. The calculated orbital Hall conductivities in Figs.~\ref{fig4}c and d show that $\sigma_{xy}^{L_x}$ reverses sign between FE$_1$ and FE$_2$, with nearly identical magnitudes and opposite signs for $\mu$ below the Fermi level. In contrast, $\sigma_{xy}^{L_z}$ remains essentially unchanged upon ferroelectric switching, with the two curves nearly overlapping throughout the calculated range of $\mu$. This is the transport counterpart of Eq.~(\ref{eq:switch}).

\section{Discussion}

In summary, we have shown that sliding ferroelectricity can switch orbital altermagnetism component by component. When the two ferroelectric states are related by $M_z$, ferroelectric switching reverses the in-plane components of $\bm{L}(\bm{k})$ and preserves the out-of-plane component. First-principles calculations for bilayer CuCl$_2$ confirm this behavior: $L_x(\bm{k})$ reverses while $L_z(\bm{k})$ is unchanged, and correspondingly $\sigma_{xy}^{L_x}$ changes sign while $\sigma_{xy}^{L_z}$ is preserved. Together with the switching barrier of about $18$~meV per unit cell, these results suggest orbital-altermagnetic sliding multiferroics as nonvolatile elements for orbital transport and memory.

\section{Methods}

First-principles calculations were performed within the framework of
density functional theory (DFT) as implemented in the Vienna Ab initio
Simulation Package~\cite{KRESSE199615}. The projector-augmented-wave
method~\cite{PhysRevB.50.17953} was employed to describe the
electron-ion interactions, and the Perdew-Burke-Ernzerhof
functional~\cite{PhysRevLett.77.3865} within the generalized gradient
approximation was used to describe the exchange-correlation
interactions. The plane-wave energy cutoff was set to 500 eV.
The convergence criteria for the electronic self-consistent iterations
and ionic relaxation were $10^{-6}$ eV and $10^{-2}$ eV/\AA,
respectively. A $7\times9\times1$ Monkhorst-Pack $k$-point mesh was
adopted for Brillouin-zone sampling. To account for the localized
Cu $3d$ electrons, the DFT+$U$ approach~\cite{PhysRevB.57.1505}
was employed with an effective Hubbard parameter $U_{\mathrm{Cu}}=4$~eV
~\cite{PhysRevB.73.195107}. A vacuum layer of 20 \AA{} was introduced
along the out-of-plane direction to eliminate spurious interactions
between periodic images. The weak interlayer van der Waals interactions
were described using Grimme's DFT-D3 method
~\cite{10.1063/1.3382344} with zero damping.
The electric polarization was evaluated using the Berry-phase
method~\cite{Resta01111992,PhysRevB.47.1651,RevModPhys.66.899}.
The minimum-energy path and the corresponding energy
barrier between FE$_1$ and FE$_2$ were determined using
the climbing-image nudged elastic band method
~\cite{10.1063/1.1329672}. Maximally localized Wannier functions
were constructed using the Wannier90 package
~\cite{Pizzi2020Wannier90} by projecting the Bloch states onto
the Cu $d$ and Cl $p$ orbitals; the Wannier-interpolated bands closely
reproduce the first-principles bands (Supplementary Fig.~S5). Based on the resulting Wannier
Hamiltonian, the orbital Hall conductivity was calculated using
WannierTools~\cite{WU2018405} with a dense
$1501\times1501\times1$ $k$-point mesh and
$\eta=0.002$ eV; the $k$-point convergence is shown in Supplementary Fig.~S6.

\bibliography{ref}

\section*{Acknowledgments}
\textit{This work was supported by the Singapore Ministry of Education (MOE) Academic Research Fund (AcRF) Tier 2 grant (MOE-T2EP50125-0019).
Y.S.A. acknowledges support from the Kwan Im Thong Hood Cho Temple Early Career Chair Professorship.
W.W. acknowledges support from the National Key R\&D Program of China (Grant No.  2022YFA1402600) and the National Natural Science Foundation of China (Grant No. 12274321). X.Z. acknowledges support from the National Natural Science Foundation of China (Grant No. 12674307).
J.W., Q.L., and Y. Li acknowledge financial support from the China Scholarship Council (CSC). Y. Liu acknowledges support from the Shandong Provincial Government Overseas Study Program and the National Natural Science Foundation of China (Grant No. 12404302).
}

\end{document}